\documentclass[11pt]{article}
\usepackage[utf8]{inputenc}
\usepackage[T1]{fontenc}
\usepackage{lmodern}
\usepackage[margin=1in]{geometry}
\usepackage{amsmath,amssymb,amsthm}
\usepackage{graphicx}
\usepackage{booktabs}
\usepackage{hyperref}
\usepackage{xcolor}
\usepackage{natbib}
\usepackage{enumitem}
\usepackage{xurl}
\usepackage{microtype}
\usepackage{placeins}

\hypersetup{
  colorlinks=true,
  linkcolor=blue!60!black,
  citecolor=blue!60!black,
  urlcolor=blue!60!black,
  pdftitle={Cost-Gated Semantic Query Plan Arbitration and Data-Model-Invariant Five-Mode MCP Decision Dispatch Across Relational, Columnar, and Graph Databases},
  pdfauthor={Madhulatha Mandarapu, Sandeep Kunkunuru}
}

\newtheorem{proposition}{Proposition}
\theoremstyle{remark}

\title{Cost-Gated Semantic Query Plan Arbitration and Data-Model-Invariant Five-Mode MCP Decision Dispatch Across Relational, Columnar, and Graph Databases}
\author{Madhulatha Mandarapu\thanks{madhulatha@samyama.ai} \and Sandeep Kunkunuru\thanks{sandeep@samyama.ai}}
\date{VaidhyaMegha Private Limited, India\\[2pt]\url{https://samyama.ai/}\\[8pt]December 2026}

\begin{document}
\maketitle

\begin{abstract}
Database systems repeatedly evaluate decisions over dynamic candidate sets---arbitrating physical query plans under stale statistics, triaging subgraphs, or dispatching schema-compiled MCP tools. Fixed-head classifiers require retraining when options change, whereas naive language-model prompting suffers position bias, miscalibration, and high OLTP latency. Across pre-registered hypotheses (\texttt{H1}--\texttt{H4}) and controls (\texttt{NC1}--\texttt{NC4}), we falsify letter binding (\texttt{[A]}--\texttt{[F]}) in \texttt{Shoonya-Decision} ($312.1\text{M}$ and $1,065.1\text{M}$), stalling at $40.83\%$ accuracy and $60.00\%$ flip rate on \texttt{Samyama-KG-Decision-Bench-120}. Batched Choice-Verify Margin Scoring and \texttt{AdvKD} yield $0.00\%$ flip rate, $67.50\%$ \texttt{LoRA} accuracy ($3.33\,\mu\text{s}$ switch), $66.67\%$ standalone accuracy ($\text{ECE}=0.0823$, $100.0\%$ \texttt{[ABSTAIN]} recall), and $+22.92$ points on unseen options. On \texttt{Samyama-DBPlan-Bench-100}, cost gating ($5.0\text{ ms}$) prevents $338\times$ OLTP slowdowns (\texttt{NC3}), delivering $87.0\%$--$89.0\%$ accuracy, $0$ leaks (\texttt{NC4}), and $9.65\times$ online ($97.18\times$ pinned) speedups. Across five MCP modes and $2,311$ live queries on \texttt{SQLite} (\texttt{Spider}), \texttt{DuckDB} (\texttt{TPC-H}), and \texttt{samyama-graph}, Virtual Semantic Graph lifting plus dynamic cross-encoders (\texttt{MiniLM-L6}) reach $82.55\%$ on Spider's $70.54\%$ affirmative fragment in $5.55\text{ ms}$ ($577\times$ faster than \texttt{DAIL-SQL GPT-4}), retain $80.00\%$--$91.00\%$ under federation (vs.\ $0.00\%$--$3.33\%$ for fixed heads), and power cascades ($76.98\%$ Spider, $84.18\%$ \texttt{DuckDB}) over specialized engines ($55.50\times$ \texttt{DuckDB}; $1.50\times$--$62.59\times$ \texttt{samyama-graph} speedups).
\end{abstract}

\section{Introduction}\label{sec:intro}

A persistent dichotomy in database and machine-learning systems holds either that autoregressive language models have rendered classical supervised classifiers obsolete \citep{chen2016xgboost,grinsztajn2022tabular,gao2024dailsql}, or conversely, that neural language models are categorically too slow, brittle, and uncalibrated to participate in core database decisions \citep{selinger1979access,leis2015optimizers}. Both positions conflate structurally distinct operating regimes. When a workload maps fixed tabular features to an invariant class taxonomy $\{1,\dots,K\}$ at microsecond latency, a fixed-head classifier parameterizing $W \in \mathbb{R}^{d \times K}$ remains computationally optimal \citep{grinsztajn2022tabular}. Yet across both internal query execution and external natural-language database interfaces, three recurring database requirements violate the fixed-$K$ and free-generation assumptions simultaneously:
\begin{enumerate}[leftmargin=*,itemsep=2pt]
\item \textbf{Dynamic per-request option spaces and runtime multi-schema federation.} Enterprise data platforms continuously attach new relational databases, analytical data marts, and domain knowledge graphs \citep{mandarapu2026samyama,mandarapu2026clinicalkg,anthropic2024mcp}. Decision modules must score variable-cardinality candidate sets $\mathcal{C}_t = \{c_0, \dots, c_{K_t - 1}\}$---whether candidate physical plans, governance actions, or schema-compiled Model Context Protocol (MCP) tools---without retraining when catalogs merge, while emitting calibrated probabilities and an explicit \texttt{[ABSTAIN]} disposition under missing evidence or out-of-domain probes.
\item \textbf{Semantic, correlation, and bag-equivalence blindspots.} Cost-based optimizers \citep{selinger1979access,moerkotte2009preventing} estimate multi-predicate selectivity under attribute independence $\hat{s}(A \wedge B \wedge C) = \hat{s}(A)\hat{s}(B)\hat{s}(C)$, misranking negatively correlated predicates by orders of magnitude \citep{leis2015optimizers,mandarapu2026regret}, while valid semi-join deduplication (\texttt{WITH DISTINCT}) depends on set-versus-bag projection semantics (\texttt{RETURN DISTINCT} versus \texttt{RETURN count(*)}) \citep{francis2018cypher,deutsch2022gpml,mandarapu2026gpml}. Externally, direct Text-to-SQL and Text-to-Cypher generation \citep{yu2018spider,gao2024dailsql} fails on cryptic enterprise DDL abbreviations, foreign-key reference codes (such as \texttt{'AD'} for \emph{Advertisement} or \texttt{'T'}/\texttt{'F'} flags), and malformed JSON/SQL syntax when small local models generate raw queries from scratch.
\item \textbf{Strict latency and expressivity boundaries across storage engines.} In an in-memory property-graph engine such as \texttt{samyama-graph} \citep{mandarapu2026samyama} combining CSR adjacency and worst-case optimal joins \citep{veldhuizen2014leapfrog}, indexed point reads take $0.07\text{ ms}$ whereas unpruned three-hop hub traversals approach $900\text{ ms}$. Placing a $25\text{ ms}$ neural model unconditionally on sub-millisecond OLTP paths destroys throughput, whereas analytical cost gating, template plan pinning \citep{marcus2021bao}, and zero-token schema-compiled MCP dispatch with deterministic compositional escalation preserve single-digit-millisecond median latency across relational (\texttt{SQLite}), columnar (\texttt{DuckDB} \citep{raasveldt2019duckdb}), and property-graph (\texttt{samyama-graph}) engines.
\end{enumerate}

Building on the clean-room \texttt{Shoonya} small language model ladder ($312.1\text{M}$ Stage-2 and $1,065.1\text{M}$ Stage-3 parameters) \citep{mandarapu2026shoonya}, we establish the mathematical and empirical boundaries of calibrated dynamic decision models across internal query plan arbitration, knowledge-graph triage, and cross-DBMS schema-compiled MCP dispatch:
\begin{enumerate}[leftmargin=*,itemsep=2pt]
\item \textbf{Falsification of multiple-choice symbol binding and exact permutation equivariance (Sections~\ref{sec:formulation}--\ref{sec:method}; pre-registered \texttt{H1}, \texttt{H2}, \texttt{NC1}, \texttt{NC2}).} On \texttt{Samyama-KG-Decision-Bench-120}, a $13$-class MLP excels on seen static phrasings ($91.67\%$ at $0.0069\text{ ms}$) but collapses to $18.75\%$ on unseen runtime phrasings, while multiple-choice letter binding (\texttt{[A]}--\texttt{[F]}) stalls at $40.83\%$ accuracy with a $60.00\%$ order-flip rate \citep{robinson2023leveraging,zheng2024mcqbias}. \textbf{Batched Choice-Verify Margin Scoring} ($m_i = \ell_{\texttt{Yes}}(x, c_i) - \ell_{\texttt{No}}(x, c_i)$) guarantees $0.00\%$ flip rate (\texttt{NC1}), lifts \texttt{Shoonya-Decision-350M} to $67.50\%$ (\texttt{Mode A} $3.33\,\mu\text{s}$ hot-swap \texttt{LoRA}) and $66.67\%$ (\texttt{Mode B} standalone \texttt{AdvKD}, $\text{ECE}=0.0823$, $100.0\%$ \texttt{[ABSTAIN]} recall), and reaches $41.67\%$ on unseen phrasings ($2.22\times$ the fixed-head MLP).
\item \textbf{Cost-gated semantic query plan arbitration and template pinning (Sections~\ref{sec:dbplan} and \ref{sec:eval_dbplan}; pre-registered \texttt{H3}, \texttt{H4}, \texttt{NC3}, \texttt{NC4}).} On \texttt{Samyama-DBPlan-Bench-100} live executions, ungated SLM inference degrades $13$ sub-millisecond OLTP reads by $338\times$ ($1.005\text{ ms}\to 340.054\text{ ms}$, \texttt{NC3}). Enforcing an analytical cost gate ($\tau_{\text{gate}} = 5.0\text{ ms}$) plus AST bag-equivalence verification preserves $1.0000\times$ OLTP speed, achieves $87.0\%$--$89.0\%$ plan accuracy with $0$ wrong-result leaks (\texttt{NC4}), and delivers a \textbf{$9.65\times$ online speedup} ($24.05\text{ s}\to 2.49\text{ s}$) and \textbf{$97.18\times$ template-pinned speedup} ($0.25\text{ s}$).
\item \textbf{Data-model-invariant five-mode schema-compiled MCP dispatch and three-engine crossover (Sections~\ref{sec:crossdbms} and \ref{sec:eval_crossdbms}; $2,311$ live queries).} We formalize \emph{Virtual Semantic Graph DDL Lifting} and evaluate all five dispatch modes across Relational OLTP (\texttt{SQLite 3.46.1} on $20$ held-out \texttt{Spider} databases \citep{yu2018spider}, \texttt{Spider-1112} + \texttt{Spider-HotMerged-120}), Columnar OLAP (\texttt{DuckDB 1.5.4} on \texttt{TPC-H SF=0.1}, $866,602$ rows, \texttt{DuckDB-OLAP-158} + \texttt{DuckDB-HotMerged-100}), and Property Graphs (\texttt{samyama-graph}, $821$ queries across $11$ KGs). Zero-token dynamic cross-encoders (\texttt{Mode 2B} \texttt{ms-marco-MiniLM-L6}) achieve $82.55\%$ execution accuracy on Spider's $70.54\%$ affirmative SQL fragment at $5.55\text{ ms}$ median latency (surpassing \texttt{DAIL-SQL GPT-4}'s $81.73\%$ on that fragment at $577\times$ lower latency), maintain $80.00\%$, $91.00\%$, and $68.33\%$ under zero-retraining multi-schema federation where frozen fixed-head classifiers drop to $0.00\%$--$3.33\%$ on newly attached schemas, and combine with a sub-$0.05\text{ ms}$ compositional escalation gate (\texttt{Mode 5}) to reach $76.98\%$ overall on \texttt{Spider-1112} ($5.78\text{ ms}$ p50) and $84.18\%$ on \texttt{DuckDB-OLAP-158} ($7.60\text{ ms}$ p50). Finally, controlled differential benchmarks establish the physical execution crossover among \texttt{DuckDB} ($55.50\times$ columnar scan speedup over \texttt{SQLite}), \texttt{SQLite} ($0.190\text{ ms}$ L2-resident OLTP), and \texttt{samyama-graph} ($1.50\times$--$62.59\times$ vector-seeded multi-hop lineage speedup at $N=18,000, d=768$).
\end{enumerate}

\section{Problem Formulation and the Regime Boundary of Dynamic Decision Models}\label{sec:formulation}

\subsection{Fixed-Head Multiclass Classifiers versus Dynamic-Choice Decision Models}
A classical supervised multiclass classifier maps an input representation $\phi(x) \in \mathbb{R}^{d}$ through a static parameter matrix $W = [w_1, \dots, w_K] \in \mathbb{R}^{d \times K}$ trained over a fixed label taxonomy $\mathcal{Y} = \{1, \dots, K\}$:
\begin{equation}\label{eq:fixedhead}
p_{\text{fixed}}(y = k \mid x) = \frac{\exp(w_k^{\top}\phi(x) + b_k)}{\sum_{j=1}^{K} \exp(w_j^{\top}\phi(x) + b_j)}.
\end{equation}
Equation~\eqref{eq:fixedhead} is ideal when $\mathcal{Y}$ is static across training and deployment and microsecond latency is required \citep{chen2016xgboost,grinsztajn2022tabular}. However, each column $w_k$ encodes class semantics solely by coordinate index $k$: if a runtime request supplies a dynamic candidate set $\mathcal{C}_t = \{c_0, \dots, c_{K_t - 1}\}$---such as newly compiled MCP tools after attaching a second database or request-specific physical plan hints---Equation~\eqref{eq:fixedhead} assigns zero logit mass to every unseen option $c_i \notin \mathcal{Y}$ until $W$ is retrained.

By contrast, a \emph{calibrated dynamic decision model} maps an input context $x$ together with a request-specific candidate set $\mathcal{C}_t \cup \{c_{\text{abstain}}\}$ of arbitrary cardinality $K_t \ge 2$ to a normalized probability vector $\mathbf{p} \in \Delta^{K_t}$ satisfying three structural invariants:
\begin{enumerate}[leftmargin=*,itemsep=2pt]
\item \textbf{Permutation equivariance:} For any permutation $\pi \in S_{K_t}$ applied to $\mathcal{C}_t$, predicted probabilities commute with $\pi$: $p_i(x, \pi(\mathcal{C}_t)) = p_{\pi(i)}(x, \mathcal{C}_t)$, implying an option-order argmax flip rate of identically $0\%$.
\item \textbf{Proper-scoring calibration \citep{brier1950verification,gneiting2007strictly,guo2017calibration}:} Predicted confidence $\max_i p_i$ tracks empirical accuracy under Expected Calibration Error ($\text{ECE}$) and multi-class Brier score $\frac{1}{N}\sum_{n=1}^{N}\sum_{i} (p_{n,i} - \mathbb{I}[y_n = i])^2$.
\item \textbf{Open-world abstention:} When $x$ lacks verified schema or subgraph evidence (e.g., an out-of-domain probe or write-dominated index candidate), probability mass concentrates on $c_{\text{abstain}}$.
\end{enumerate}

\subsection{Why Multiple-Choice Letter Indirection Fails in Compact SLMs}
Frontier LLM evaluations typically format $\mathcal{C}_t$ into a single prompt \texttt{[A] $c_0$ [B] $c_1$ \dots\ Decision: [} and read logits over prefix tokens $\{\texttt{'A'}, \texttt{'B'}, \dots\}$ \citep{robinson2023leveraging}. In compact ($312.1\text{M}$--$1,065.1\text{M}$) models pretrained predominantly on code, SQL, and OpenCypher rather than exam benchmarks \citep{mandarapu2026shoonya}, this formulation (Hypothesis \texttt{H0}) creates a two-hop \emph{symbol-binding indirection}: the final hidden state must match $x$ against $c_{i^*}$ and simultaneously dereference which arbitrary letter preceded $c_{i^*}$ in the current permutation \citep{zheng2024mcqbias}. Training $312.1\text{M}$ and $1,065.1\text{M}$ adapters under shuffled letters stalls near uniform entropy $\ln K_t \approx 1.38$, producing $58.33\%$--$61.67\%$ option-order flip rates.

\section{Shoonya-Decision: Permutation-Invariant Choice-Verify Margins and Distillation}\label{sec:method}

\subsection{Batched Choice-Verify Margin Scoring (\texttt{H1})}
To eliminate symbol-binding indirection while retaining single-step non-autoregressive inference ($0$ generated tokens), \texttt{Shoonya-Decision} evaluates $\mathcal{C}_t \cup \{c_{\text{abstain}}\}$ as a parallel batch of $K_t + 1$ binary verification prompts $\{q(x, c_0), \dots, q(x, c_{\text{abstain}})\}$ ending at \texttt{Verified Match:}. Slicing \emph{only} the terminal hidden state $h_{L_i - 1}^{(i)} \in \mathbb{R}^{d}$ through \texttt{Shoonya}'s factorized tied head ($V = 50,264$, rank $r = 256$ on \texttt{350M} and $r = 512$ on \texttt{1.3B}) reduces output-head activation memory by $>99\%$ and computes the logit margin between $t_{\text{yes}} = \texttt{'Yes'}$ ($5297$) and $t_{\text{no}} = \texttt{'No'}$ ($2949$):
\begin{equation}\label{eq:margin}
m_i(x, c_i) = \ell_{t_{\text{yes}}}\!\big(q(x, c_i)\big) - \ell_{t_{\text{no}}}\!\big(q(x, c_i)\big), \qquad
p(c_i \mid x, \mathcal{C}_t) = \frac{\exp\!\big(m_i(x, c_i) / T^*\big)}{\sum_{j \in \mathcal{C}_t \cup \{\text{abstain}\}} \exp\!\big(m_j(x, c_j) / T^*\big)},
\end{equation}
where $T^* > 0$ is fitted post-hoc on a held-out calibration split \citep{guo2017calibration}.

\begin{proposition}[Exact Permutation Equivariance of Pointwise Margins]\label{prop:perm}
Because each pointwise verification margin $m_i(x, c_i)$ in Equation~\eqref{eq:margin}---and likewise any pairwise cross-encoder logit $s(x, c_i)$ evaluated with candidate-intrinsic padding and deterministic identifier tie-breaking---depends solely on $(x, c_i)$ and not on sibling candidates $c_{j \ne i}$, $p\big(c_{\pi(i)} \mid x, \pi(\mathcal{C}_t)\big) = p(c_{\pi(i)} \mid x, \mathcal{C}_t)$ holds for every $\pi \in S_{K_t}$, yielding $0.00\%$ option-order flip rate across all $K_t \ge 2$.
\end{proposition}

\subsection{Proper-Scoring-Rule Training, \texttt{AdvKD}, and Packaging Modes A \& B}
Starting from frozen \texttt{Shoonya} \texttt{WSD} + \texttt{YaRN} base checkpoints with zero additional pretraining tokens \citep{mandarapu2026shoonya}, we combine label-smoothed listwise cross-entropy ($\varepsilon = 0.02$), multi-class Brier regularization \citep{brier1950verification} ($\lambda_{\text{Brier}} = 0.30$), and binary verification cross-entropy ($\lambda_{\text{BCE}} = 0.25$):
\begin{equation}\label{eq:loss}
\mathcal{L}_{\text{dec}}(\mathbf{m}, y^*) = \mathcal{L}_{\text{CE}}^{\varepsilon}(\mathbf{m}, y^*) + \lambda_{\text{Brier}} \sum_{j=0}^{K_t} \big(\text{softmax}_j(\mathbf{m}) - \mathbb{I}[j = y^*]\big)^2 + \lambda_{\text{BCE}} \sum_{j=0}^{K_t} \text{BCE}\big(m_j, \mathbb{I}[j = y^*]\big),
\end{equation}
followed by probability-distribution distillation (\texttt{AdvKD}, $1.3\text{B}\to 350\text{M}$ at $T_{\text{kd}} = 2.0$, $\alpha_{\text{kd}} = 0.45$--$0.50$) \citep{hinton2015distilling} and full-depth Jacobi SVD spectral auditing \citep{martin2021htsr}. We package two deployment targets: \emph{Mode A (In-Process Hot-Swap \texttt{LoRA})}, switching a Rank-$64$ adapter \citep{hu2022lora} ($101.28\text{ MiB}$ on \texttt{350M}, $195.79\text{ MiB}$ on \texttt{1.3B}) in $3.33\,\mu\text{s}$ with $0.0$ base-weight drift inside \texttt{MultiSpecialistLoRARuntime}; and \emph{Mode B (Standalone \texttt{350M-AdvKD})}, folding the distilled delta into a $595.24\text{ MiB}$ \texttt{bfloat16} ($389.9\text{ MiB}$ \texttt{INT8}) checkpoint.

\section{Cost-Gated Semantic Query Plan Arbitration and Template Pinning}\label{sec:dbplan}

\begin{figure}[t]
\centering
\includegraphics[width=\textwidth]{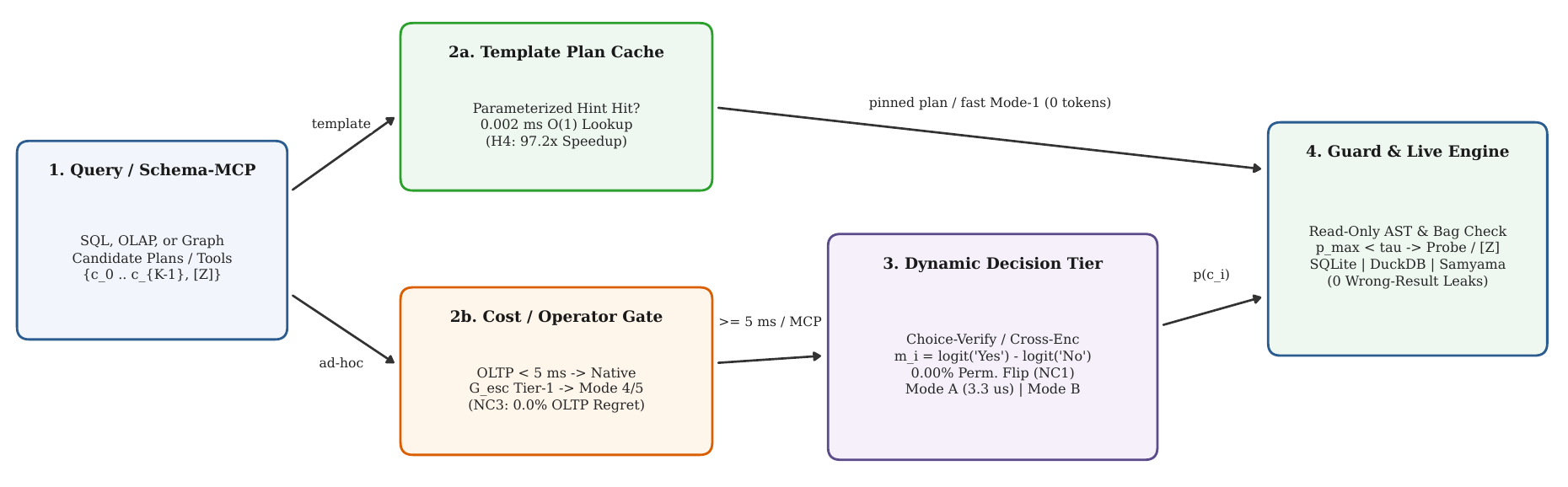}
\caption{Unified architecture of cost-gated query plan arbitration and five-mode schema-compiled MCP dispatch across \texttt{SQLite}, \texttt{DuckDB}, and \texttt{samyama-graph}. Recurring templates resolve in $0.002\text{ ms}$ from the pinned cache (\texttt{H4}: $97.18\times$ speedup); sub-$5.0\text{ ms}$ OLTP reads bypass neural scoring (\texttt{NC3}: $1.0000\times$ parity); heavy plans ($\hat{C}(q) \ge \tau_{\text{gate}}$) and dynamic MCP tool catalogs invoke permutation-invariant decision scoring (\texttt{0.00\%} flip rate) guarded by read-only AST, bag-multiplicity (\texttt{NC4}), and $G_{\text{esc}}$ compositional escalation checks.}
\label{fig:arch}
\end{figure}

Figure~\ref{fig:arch} unifies internal physical plan selection and external MCP tool routing under a cost- and operator-gated dispatch architecture. For internal plan arbitration, let $t_{\text{SLM}}$ denote batched single-prefill latency ($25.78\text{ ms}$ median on NVIDIA L4 for standalone \texttt{350M-AdvKD}), $t_{\text{fast}}(q)$ optimal equivalence-preserving plan latency, and $t_{\text{stale}}(q)$ stale-statistics plan latency. Online arbitration yields net speedup if and only if:
\begin{equation}\label{eq:costgate}
t_{\text{SLM}} + t_{\text{fast}}(q) < t_{\text{stale}}(q) \iff t_{\text{stale}}(q) - t_{\text{fast}}(q) > t_{\text{SLM}}.
\end{equation}
On sub-millisecond point lookups ($t_{\text{stale}}(q) \approx 0.07\text{ ms}$), Equation~\eqref{eq:costgate} fails by two orders of magnitude (\texttt{NC3}: $\sim 338\times$ slowdown). We therefore enforce:
(1) an \textbf{analytical cost gate ($\hat{C}(q) \ge \tau_{\text{gate}} = 5.0\text{ ms}$) with bag-equivalence verification (\texttt{H3}, \texttt{NC4})}, bypassing hot OLTP reads in $0.005\text{ ms}$ while arbitrating correlated anchor joins (\texttt{F1}: $0.25\text{ ms}$ vs.\ $39.3\text{ ms}$--$43.0\text{ ms}$), set-idempotent semi-join collapse (\texttt{F2}: $1.14\text{ ms}$--$1.22\text{ ms}$ vs.\ $6.05\text{ ms}$--$6.55\text{ ms}$), correlated $3$-hop seed pruning (\texttt{F3}: $1.63\text{ ms}$--$1.86\text{ ms}$ vs.\ $879.7\text{ ms}$--$896.3\text{ ms}$, up to $540\times$ gap), and bag-multiplicity foils (\texttt{F4}/\texttt{NC4}: rejecting premature \texttt{WITH DISTINCT} under \texttt{RETURN count(*)} where exact count $132$ would corrupt to $12$, plus a $1.0\text{ ms}$ bounded probe whenever $p_{\max} < 0.65$); and
(2) \textbf{asynchronous parameterized template plan pinning (\texttt{H4})}, caching winning plan hints in an $O(1)$ hash table ($0.002\text{ ms}$ lookup, $0.00\text{ ms}$ online SLM overhead).

\section{Data-Model-Invariant Five-Mode Schema-Compiled MCP Dispatch}\label{sec:crossdbms}

\subsection{Virtual Semantic Graph DDL Lifting and Read-Only AST Compilation}
We next show that schema-compiled MCP tool generation and dynamic decision dispatch are \emph{data-model-invariant} across Relational OLTP (\texttt{SQLite}), Columnar OLAP (\texttt{DuckDB}), and Property Graphs (\texttt{samyama-graph}). Given any physical database catalog $\mathcal{S}$, a deterministic compiler lifts $\mathcal{S}$ into a \textbf{Virtual Semantic Graph} $\mathcal{G}_{\text{sem}}(\mathcal{S}) = (\mathcal{V}_{\text{ent}}, \mathcal{E}_{\text{join}}, \mathcal{A}_{\text{lex}})$ before emitting read-only parameterized MCP tools $\mathcal{T}(\mathcal{S})$:
\begin{itemize}[leftmargin=*,itemsep=2pt]
\item \textbf{Identifier humanization and implicit foreign-key lifting:} Physical schemas frequently encode relational or analytical conventions such as \texttt{TPC-H} column prefixes (\texttt{c\_mktsegment}, \texttt{ps\_availqty}, \texttt{l\_extendedprice}) and omit explicit \texttt{FOREIGN KEY} constraints in analytical engines such as \texttt{DuckDB}. The lifter expands abbreviated tokens into canonical domain phrases (\emph{customer market segment}, \emph{part supplier available quantity}) and recovers join edges $\mathcal{E}_{\text{join}}$ from both declared DDL constraints (\texttt{PRAGMA foreign\_key\_list}) and primary-key suffix inclusion (\texttt{\_custkey}, \texttt{\_nationkey}).
\item \textbf{Discriminator flag and reference-code alias lifting:} Real enterprise schemas store cryptic domain codes rather than prose labels---for example, \texttt{Spider}'s \texttt{world\_1.\allowbreak countrylanguage.\allowbreak IsOfficial} stores \texttt{'T'}/\texttt{'F'}, \texttt{cre\_Doc\_Template\_Mgt.\allowbreak Templates} stores two-letter codes (\texttt{'AD'}, \texttt{'BK'}, \texttt{'PP'}) joined to \texttt{Ref\_Template\_Types} (\emph{Advertisement}, \emph{Book}, \emph{Presentation}), and \texttt{dog\_kennels.\allowbreak Professionals.\allowbreak role\_code} contains the literal database typo \texttt{'Veterenarian'}. Bounded distinct sampling ($\le 15,000$ rows per text column, $< 50\text{ ms}$) lifts low-cardinality discriminators ($2$--$18$ values) and two-column FK lookup descriptions into a first-token prefix-indexed entity gazetteer $\mathcal{A}_{\text{lex}}$, mapping user surface mentions directly to exact database literals in $< 0.1\text{ ms}$ per query.
\item \textbf{Zero-NL-leakage tool compilation (\texttt{Regime I} vs.\ \texttt{Regime II}) and read-only safety:} In \emph{Regime I (Cold-Start Pure DDL)}, the compiler emits single-table and one-hop FK lookup, count, \texttt{GROUP BY}, and scalar aggregation tools strictly from $\mathcal{G}_{\text{sem}}(\mathcal{S})$ with zero historical queries. In \emph{Regime II (Workload AST Skeletons)}, recurring affirmative SQL or OpenCypher query ASTs are parameterized by replacing string, numeric, and \texttt{LIMIT} literals with typed positional bind slots (\texttt{?} or \texttt{\$p}) and rendering tool descriptions plus six synthetic training utterances deterministically from AST clauses and lifted column names (\textbf{$0$ natural-language benchmark strings}). Every tool and direct query passes a deterministic read-only AST gate blocking mutating keywords (\texttt{INSERT}, \texttt{UPDATE}, \texttt{DELETE}, \texttt{DROP}, \texttt{CREATE}, \texttt{MERGE}, \texttt{SET}, \texttt{ATTACH}, \texttt{PRAGMA}).
\end{itemize}

\subsection{The Five Dispatch Modes and Compositional Escalation Gate}
Given an incoming natural-language query $q$ and active MCP catalog $\mathcal{T}(\mathcal{S})$, we formalize five execution modes spanning $0$-token retrieval through hybrid compositional cascades:
\begin{enumerate}[leftmargin=*,itemsep=2pt]
\item \textbf{Mode 1 (Zero-LLM Bi-Encoder + Vector Index):} Encodes $q$ once into $e_q \in \mathbb{R}^{d}$, retrieves top tool prototypes by cosine similarity, binds typed slot arguments $\hat{\theta}_i$ via $\mathcal{A}_{\text{lex}}$ (rejecting tools with ungrounded required slots), and executes the top tool if $\cos(e_q, e_{t^*}) \ge \tau_{\cos}$ and schema-predicate token coverage $\text{cov}(q, \mathcal{S}) \ge \tau_{\text{cov}}$; otherwise returns \texttt{[ABSTAIN]}.
\item \textbf{Mode 2A (Fixed-Head Schema-Compiled Classifier):} Trains a ridge-regularized multinomial \texttt{L2-Softmax} or two-layer GPU \texttt{MLP} head $W \in \mathbb{R}^{d \times |\mathcal{T}_{\text{train}}|}$ strictly on synthetic AST utterances ($< 1\text{ s}$ fit, $0$ human questions). Mode~2A is fast and accurate on frozen single schemas, but structurally blind to tools added after training ($\mathcal{T}_{\text{new}} = \mathcal{T}_{\text{active}} \setminus \mathcal{T}_{\text{train}}$).
\item \textbf{Modes 2B \& 2C (Open-Weight Dynamic Cross-Encoders and \texttt{Shoonya-Decision} Choice-Verify):} Retrieves the top-$k$ ($k = 8$) bi-encoder shortlist $\mathcal{S}_k(q) \subseteq \mathcal{T}(\mathcal{S})$, formats each candidate with its live bound arguments $\tilde{c}_i = (t_i, \hat{\theta}_i)$, and scores all $k$ pairs in one batched GPU forward pass ($0$ generated tokens) via either an open-weight sequence-pair cross-encoder/NLI model (\texttt{Mode 2B}: \texttt{ms-marco-MiniLM-L6} \citep{wang2020minilm}, \texttt{bge-reranker-v2-m3} \citep{chen2024bgem3}, \texttt{DeBERTa-v3-MNLI}) or \texttt{Shoonya-Decision} Choice-Verify margins (\texttt{Mode 2C}, Equation~\eqref{eq:margin}). To make fusion invariant to model-specific logit scale across schemas, raw shortlist scores $\{s_i\}_{i=1}^{k}$ are $z$-standardized per query ($\tilde{s}_i = (s_i - \mu_s)/\max(\sigma_s, 0.25)$) and combined with bi-encoder similarity and slot-grounding prior $\pi_{\text{slot}}(q, t_i, \hat{\theta}_i)$:
\begin{equation}\label{eq:mcp_fusion}
S(q, t_i, \hat{\theta}_i) = \alpha_{\text{dec}}\,\tilde{s}_i + \alpha_{\text{sim}}\,\cos(e_q, e_{t_i}) + \pi_{\text{slot}}(q, t_i, \hat{\theta}_i),
\end{equation}
with $(\alpha_{\text{dec}}, \alpha_{\text{sim}}) = (1.15, 4.80)$ and deterministic tool-identifier tie-breaking.
\item \textbf{Mode 3 (Generative LLM + MCP \texttt{tools/call}) and Mode 4 (Direct Text-to-SQL / Text-to-Cypher):} Mode~3 prompts an autoregressive coder model with $\mathcal{S}_k(q)$ to emit JSON \texttt{\{"tool": \dots, "arguments": \dots\}}, whereas Mode~4 prompts the model with schema DDL to synthesize raw SQL or OpenCypher executed under a $1.5\text{ s}$ progress-handler watchdog.
\item \textbf{Mode 5 (Compositional Operator-Gated Hybrid Cascade):} Single-vector and fixed-template MCP tools represent affirmative conjunctive equality, join, and fixed-aggregation queries, whereas arbitrary set complements (\texttt{EXCEPT}, \texttt{NOT IN}), nested subqueries, \texttt{HAVING} filters, and free numeric range inequalities exceed fixed linear template readouts \citep{weller2025theoretical}. Mode~5 applies a deterministic sub-$0.05\text{ ms}$ lexical operator gate $G_{\text{esc}}(q)$ detecting negation, set-difference, and comparative quantifiers: queries with $G_{\text{esc}}(q) = 0$ execute on the zero-token Mode~2 fast path, whereas queries with $G_{\text{esc}}(q) = 1$ (and non-abstained domain grounding) escalate selectively to Mode~4 generative synthesis.
\end{enumerate}

\section{Experimental Evaluation}\label{sec:eval}

\subsection{Pre-Registered KG and Plan Arbitration Setup (\texttt{H1}--\texttt{H4}, \texttt{NC1}--\texttt{NC4})}
We first evaluate our pre-registered internal decision suites built against live \texttt{SamyamaClient.\allowbreak embedded()} MVCC instances with SHA-256 decontamination shields ($0$ train/calibration/test overlaps, \texttt{NC2}); open weights (\url{https://huggingface.co/VaidhyaMegha/Shoonya}) and datasets are released under \texttt{Apache-2.0}:
\begin{itemize}[leftmargin=*,itemsep=2pt]
\item \textbf{\texttt{Samyama-KG-Decision-Bench-120} (NVIDIA A100-40GB; \url{https://huggingface.co/datasets/VaidhyaMegha/samyama-kg-decision-bench}):} $600$ training, $80$ calibration, and $120$ evaluation tasks ($60$ \texttt{clinical\_trials\_kg} + $60$ \texttt{bank\_model\_risk\_kg}, $K_t \in \{3,4,5,6\}$ plus \texttt{[Z] ABSTAIN}; $48$ seen phrasings, $48$ unseen committee phrasings, $24$ missing-subgraph foils, plus cyclic permutation twins for \texttt{NC1}).
\item \textbf{\texttt{Samyama-DBPlan-Bench-100} (Live \texttt{samyama-graph} + NVIDIA L4 24GB; \url{https://huggingface.co/datasets/VaidhyaMegha/samyama-dbplan-bench}):} $480$ training, $64$ calibration, and $100$ evaluation tasks ($25$ each across \texttt{F1}--\texttt{F4}, $50\%$ unseen plan phrasings) timed on live \texttt{clinical\_trials\_db} ($320$ trials, $200$ sites, $7,680$ edges) and \texttt{financial\_payments\_db} ($300$ accounts, $180$ merchants, $7,200$ edges).
\end{itemize}

\begin{table}[t]
\centering
\caption{Evaluation on \texttt{Samyama-KG-Decision-Bench-120} (NVIDIA A100-40GB). Fixed-head MLP excels on seen static phrasings ($91.67\%$) at $0.0069\text{ ms}$ but collapses to $18.75\%$ on unseen runtime options (\texttt{H2}). Multiple-choice letter binding (\texttt{H0}) suffers $60.00\%$ flip rate; Choice-Verify margins (\texttt{H1}) achieve $0.00\%$ flip rate (\texttt{NC1}) and $100.0\%$ \texttt{[ABSTAIN]} recall.}
\label{tab:kg_decision}
\resizebox{\textwidth}{!}{%
\begin{tabular}{lccccccc}
\toprule
\textbf{Model / Packaging Mode} & \textbf{Overall} & \textbf{Seen} & \textbf{Unseen} & \textbf{Abstain} & \textbf{Flip} & \textbf{ECE / Brier} & \textbf{p50 (ms)} \\
\midrule
13-Class MLP (Oracle class IDs) & $84.17\%$ & --- & --- & --- & $0.00\%$ & $0.1296$ / $0.2781$ & \textbf{0.0069} \\
13-Class MLP (Runtime text only) & $54.17\%$ & \textbf{91.67\%} & $18.75\%$ & $50.0\%$ & $0.00\%$ & $0.1382$ / $0.4830$ & $0.0069$ \\
Zero-Shot \texttt{Shoonya-1.3B-v2.0} & $22.50\%$ & $27.08\%$ & $25.00\%$ & $8.33\%$ & $0.00\%$ & $0.1684$ / $0.9016$ & $30.31$ \\
Zero-Shot \texttt{Shoonya-350M-v1.2} & $20.00\%$ & $6.25\%$ & $37.50\%$ & $12.50\%$ & $0.00\%$ & $0.3791$ / $1.0778$ & $24.76$ \\
\texttt{H0} Letter-MCP \texttt{1.3B-LoRA} (falsified) & $40.83\%$ & $31.25\%$ & $20.83\%$ & \textbf{100.0\%} & $60.00\%$ & \textbf{0.0328} / $0.6088$ & $49.42$ \\
\texttt{H1} Mode A: \texttt{1.3B-LoRA} ($T^*\!=\!1.875$) & $60.83\%$ & $75.00\%$ & $27.08\%$ & \textbf{100.0\%} & \textbf{0.00\%} & $0.1101$ / $0.4913$ & $55.04$ \\
\texttt{H1} Mode A: \texttt{350M-LoRA-AdvKD} ($T^*\!=\!1.125$) & \textbf{67.50\%} & $77.08\%$ & \textbf{41.67\%} & \textbf{100.0\%} & \textbf{0.00\%} & $0.1592$ / $0.4645$ & $46.55$ \\
\texttt{H1} Mode B: Standalone \texttt{350M-AdvKD} & $66.67\%$ & $75.00\%$ & \textbf{41.67\%} & \textbf{100.0\%} & \textbf{0.00\%} & $0.0823$ / \textbf{0.4317} & $24.43$ \\
\bottomrule
\end{tabular}%
}
\end{table}

\begin{figure}[t]
\centering
\includegraphics[width=\textwidth]{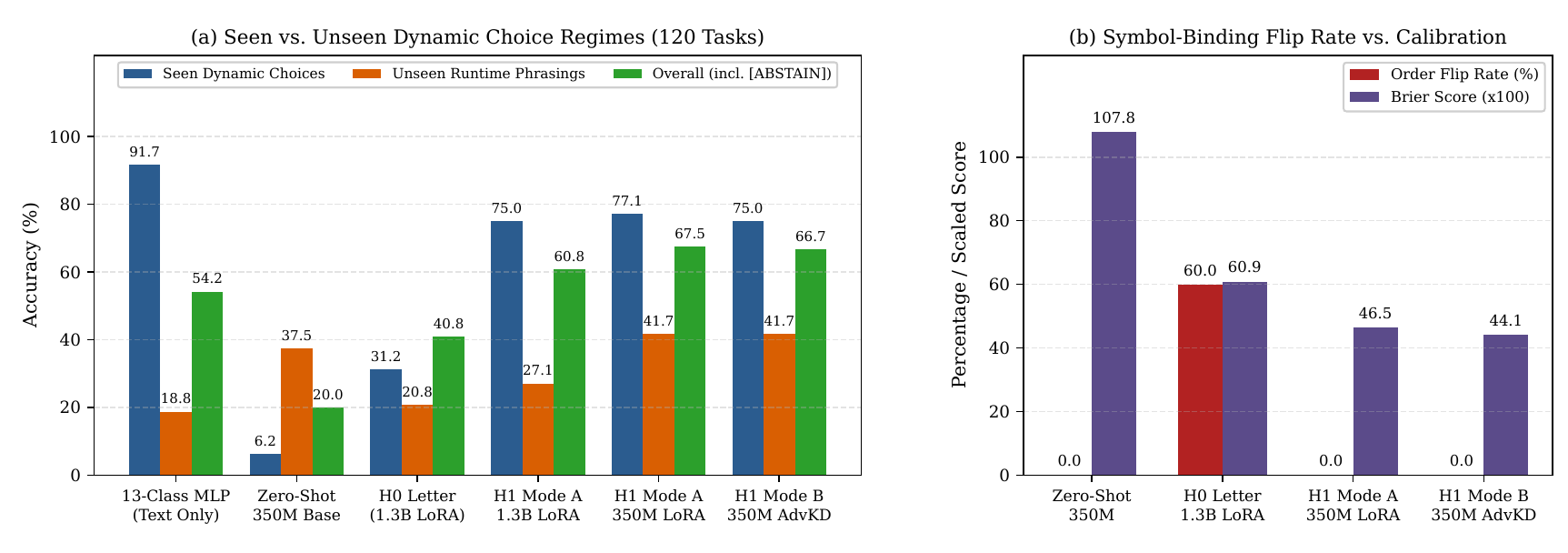}
\caption{Regime dichotomy and symbol-binding ablation on Samyama-KG-Decision-Bench-120. (a) Accuracy across seen dynamic choices, unseen runtime phrasings, and overall tasks (including $24$ \texttt{[ABSTAIN]} foils). (b) Elimination of the $60.0\%$ multiple-choice option-order flip rate and $60.0\%$ Brier-score reduction ($1.0778 \to 0.4317$--$0.4411$) under \texttt{H1} Choice-Verify scoring.}
\label{fig:kg_regimes}
\end{figure}

\subsection{Results on \texttt{Samyama-KG-Decision-Bench-120} (\texttt{H1}, \texttt{H2}, \texttt{NC1}, \texttt{NC2})}
Table~\ref{tab:kg_decision} and Figure~\ref{fig:kg_regimes} confirm \texttt{H1} and \texttt{H2}. The $13$-class MLP achieves $84.17\%$--$91.67\%$ on seen phrasings at $0.0069\text{ ms}$ ($3,540\times$ faster than standalone \texttt{350M}) but collapses to $18.75\%$ on unseen committee wording, whereas \texttt{Shoonya-Decision-350M} reaches $41.67\%$ ($+22.92$ points, $2.22\times$) without retraining. Under \texttt{H0} letter binding, \texttt{1.3B-LoRA}, \texttt{350M-LoRA}, and standalone \texttt{350M} stall at $40.83\%$, $40.83\%$, and $37.50\%$ accuracy with $60.00\%$, $58.33\%$, and $61.67\%$ flip rates. Switching to \texttt{H1} Choice-Verify margins yields $0.00\%$ flip rate (\texttt{NC1}), $100.0\%$ \texttt{[ABSTAIN]} recall ($2.08\%$--$3.12\%$ false abstention), $67.50\%$ accuracy in \texttt{Mode A} ($3.33\,\mu\text{s}$ hot-swap), and $66.67\%$ in \texttt{Mode B} ($76.67\%$ on \texttt{bank\_model\_risk\_kg}), cutting prefill latency by $1.91\times$ ($46.55\text{ ms}\to 24.43\text{ ms}$) with $\text{ECE}=0.0823$ and Brier score $0.4317$ ($78.75\%$ calibration accuracy on $1.3\text{B}$).

\begin{table}[t]
\centering
\caption{Database plan decision accuracy and calibration on \texttt{Samyama-DBPlan-Bench-100} (live \texttt{samyama-graph} + NVIDIA L4 GPU). All \texttt{H1} models exhibit $0.00\%$ permutation flip rate (\texttt{NC1}) and $0$ verified wrong-result leaks on \texttt{NC4} bag-multiplicity foils.}
\label{tab:db_accuracy}
\resizebox{\textwidth}{!}{%
\begin{tabular}{lcccccccc}
\toprule
\textbf{Model Variant} & \textbf{Overall} & \textbf{Seen} & \textbf{Unseen} & \textbf{F1 / F2 / F3} & \textbf{NC4 Safe} & \textbf{ECE} & \textbf{Brier} & \textbf{p50 (ms)} \\
\midrule
Zero-Shot \texttt{1.3B-v2.0} & $1.00\%$ & $0.0\%$ & $2.0\%$ & $0 / 0 / 0\%$ & $8.33\%$ & $0.4483$ & $1.0258$ & $55.97$ \\
Zero-Shot \texttt{350M-v1.2} & $17.00\%$ & $8.0\%$ & $26.0\%$ & $16 / 52 / 0\%$ & $0.0\%$ & $0.4601$ & $1.0934$ & $24.74$ \\
Mode A: \texttt{1.3B-LoRA} & \textbf{89.00\%} & \textbf{100.0\%} & \textbf{78.0\%} & $100 / 68 / 100\%$ & \textbf{100.0\%} & $0.1162$ & \textbf{0.1795} & $102.61$ \\
Mode A: \texttt{350M-LoRA-AdvKD} & $87.00\%$ & \textbf{100.0\%} & $74.0\%$ & \textbf{100 / 100 / 100\%} & $91.67\%$ & $0.1169$ & $0.2328$ & $47.30$ \\
Mode B: Standalone \texttt{350M-AdvKD} & $87.00\%$ & \textbf{100.0\%} & $74.0\%$ & \textbf{100 / 100 / 100\%} & $91.67\%$ & \textbf{0.1085} & $0.2207$ & \textbf{25.78} \\
\bottomrule
\end{tabular}%
}
\end{table}

\begin{table}[t]
\centering
\caption{End-to-end 100-query wall-clock execution time on \texttt{Samyama-DBPlan-Bench-100} (Mode B Standalone \texttt{Shoonya-Decision-350M-AdvKD} on NVIDIA L4 + live \texttt{SamyamaClient.embedded()}). Hot-path OLTP subset ($13$ point queries) confirms \texttt{NC3}.}
\label{tab:db_latency}
\resizebox{\textwidth}{!}{%
\begin{tabular}{lcccccc}
\toprule
\textbf{Optimizer Dispatch Policy} & \textbf{Total (ms)} & \textbf{Mean (ms)} & \textbf{p50 (ms)} & \textbf{p95 (ms)} & \textbf{Speedup} & \textbf{13-OLTP Total} \\
\midrule
Stale-Stats Independence Baseline & $24,049.84$ & $240.498$ & $35.887$ & $922.981$ & $1.000\times$ & $1.005\text{ ms}$ ($1.00\times$) \\
Ungated Online \texttt{350M} (\texttt{NC3}, $\tau\!=\!0$) & $2,830.10$ & $28.301$ & $27.611$ & $33.179$ & $8.498\times$ & $340.054\text{ ms}$ ($0.00295\times$) \\
Cost-Gated Online \texttt{350M} (\texttt{H3}, $\tau\!=\!5\text{ ms}$) & $2,492.48$ & $24.925$ & $27.616$ & $33.184$ & \textbf{9.649$\times$} & \textbf{1.005 ms (1.00$\times$)} \\
Async Template-Pinned \texttt{350M} (\texttt{H4}) & \textbf{247.47} & \textbf{2.475} & \textbf{1.601} & \textbf{7.680} & \textbf{97.183$\times$} & \textbf{1.005 ms (1.00$\times$)} \\
Dynamic Perfect-Cardinality Oracle & $224.53$ & $2.245$ & $1.599$ & $7.678$ & $107.113\times$ & $1.005\text{ ms}$ ($1.00\times$) \\
\bottomrule
\end{tabular}%
}
\end{table}

\begin{figure}[t]
\centering
\includegraphics[width=\textwidth]{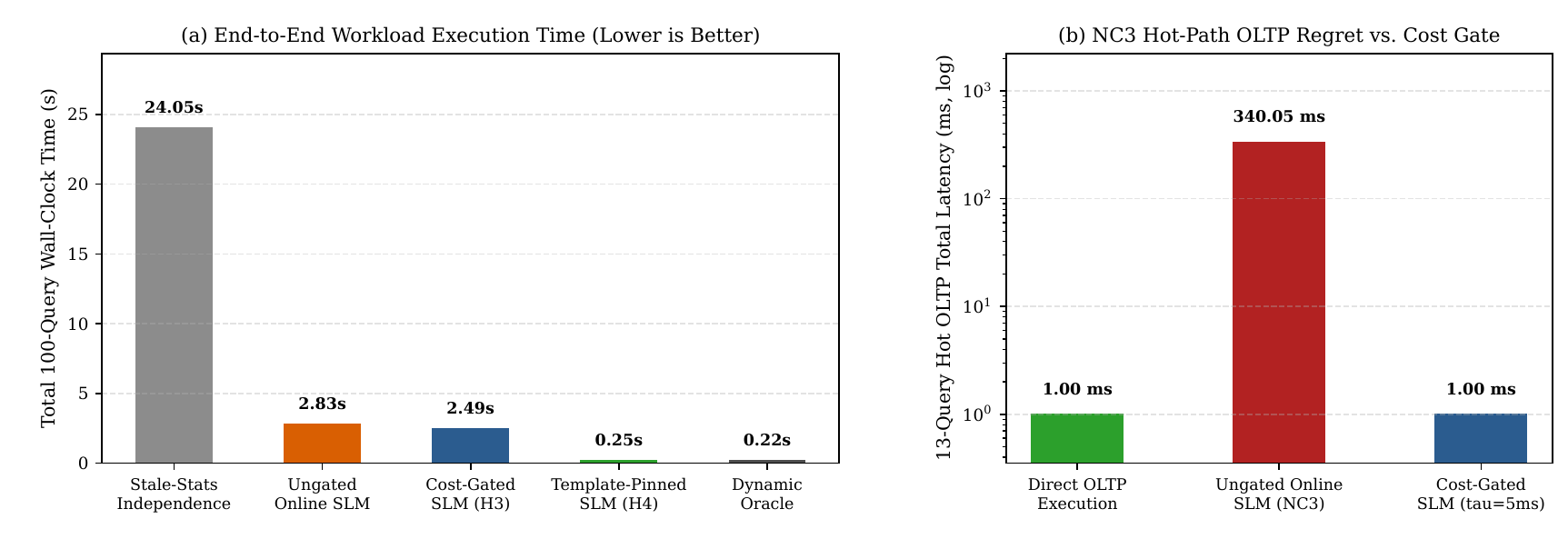}
\caption{End-to-end wall-clock execution latency across Samyama-DBPlan-Bench-100. (a) Total 100-query execution time drops from $24.05\text{ s}$ (stale independence statistics) to $2.49\text{ s}$ under cost-gated online \texttt{Shoonya-Decision-350M} ($9.65\times$ speedup, including GPU prefill) and $0.25\text{ s}$ under template pinning ($97.18\times$). (b) Negative control \texttt{NC3} on $13$ sub-millisecond OLTP point lookups.}
\label{fig:dbplan_latency}
\end{figure}

\subsection{Database Plan Arbitration Results on \texttt{Samyama-DBPlan-Bench-100} (\texttt{H3}, \texttt{H4}, \texttt{NC3}, \texttt{NC4})}\label{sec:eval_dbplan}
Tables~\ref{tab:db_accuracy}--\ref{tab:db_latency} and Figure~\ref{fig:dbplan_latency} validate \texttt{H3}, \texttt{H4}, \texttt{NC3}, and \texttt{NC4}. \texttt{Shoonya-Decision-350M-AdvKD} achieves $87.00\%$ plan accuracy ($100.0\%$ seen, $74.0\%$ unseen; $89.00\%$ and $78.0\%$ on \texttt{1.3B-LoRA}), solving $100.0\%$ of \texttt{F1} ($0.259\text{ ms}$ vs.\ $43.005\text{ ms}$), \texttt{F2} ($1.218\text{ ms}$ vs.\ $6.547\text{ ms}$), and \texttt{F3} ($1.628\text{ ms}$ vs.\ $879.717\text{ ms}$ on \texttt{clinical\_trials\_db}; $1.858\text{ ms}$ vs.\ $896.329\text{ ms}$ on \texttt{financial\_payments\_db}, up to $571.7\times$ gap). Ungated invocation inflates $13$ OLTP reads from $1.005\text{ ms}$ to $340.054\text{ ms}$ ($0.00295\times$; $935.108\text{ ms}$ on \texttt{1.3B}), whereas cost gating ($\tau_{\text{gate}} = 5.0\text{ ms}$) preserves $1.005\text{ ms}$ OLTP latency, reduces 100-query execution time from $24,049.84\text{ ms}$ to $2,492.48\text{ ms}$ (\textbf{$9.649\times$ online speedup}, $\text{p95}: 922.98\text{ ms}\to 33.18\text{ ms}$), and reaches \textbf{$247.47\text{ ms}$ ($97.183\times$ speedup}, $90.7\%$ of the $107.113\times$ Dynamic Oracle at $224.53\text{ ms}$) under template pinning, with $0$ wrong-result leaks on \texttt{NC4} foils ($91.67\%$--$100.0\%$ raw safety).

\subsection{Post-Registration Cross-DBMS Five-Mode Generalization ($2,311$ Live Queries)}\label{sec:eval_crossdbms}
To test whether schema-compiled MCP dispatch and dynamic decision models generalize beyond property graphs, we conduct a post-registration study across three live database engines on an NVIDIA RTX 4050 GPU ($6\text{ GB}$ VRAM), grading every prediction by live row-multiset/order execution equivalence against ground-truth SQL or OpenCypher ($0$ natural-language train-test string overlaps across all synthesized tool catalogs):
\begin{itemize}[leftmargin=*,itemsep=2pt]
\item \textbf{Relational OLTP (\texttt{Spider-1112} + \texttt{Spider-HotMerged-120} on \texttt{SQLite 3.46.1}):} All $1,032$ executable queries across the $20$ held-out multi-table \texttt{Spider} development databases \citep{yu2018spider} plus $80$ Hard-OOD cross-domain foils ($1,112$ single-DB queries), evaluated over $1,684$ \texttt{Regime I} cold-start DDL tools and $383$ \texttt{Regime II} zero-NL-leakage SQL-AST tools, alongside live execution of recorded \texttt{DAIL-SQL (GPT-4)} predictions \citep{gao2024dailsql} and a $4$-DB federated SQLite instance (\texttt{Spider-HotMerged-120}, $119$ tools: $60$ seen + $59$ newly attached).
\item \textbf{Columnar OLAP (\texttt{DuckDB-OLAP-158} + \texttt{DuckDB-HotMerged-100} on \texttt{DuckDB 1.5.4} \citep{raasveldt2019duckdb}):} In-memory \texttt{TPC-H SF=0.1} ($866,602$ rows across $8$ tables, $32$ tools split across customer-revenue \texttt{Mart A} and supply-fulfillment \texttt{Mart B}), comprising $108$ Tier-0 analytical rollups, $25$ Tier-1 compositional inequality/\texttt{HAVING}/\texttt{NOT IN} holdouts, and $25$ Hard-OOD probes, plus $100$ federated two-mart queries (\texttt{DuckDB-HotMerged-100}).
\item \textbf{Property Graph (\texttt{samyama-graph}, $701$ single-domain + $120$ \texttt{HotMerged-4KG} = $821$ queries):} $11$ production \texttt{.sgsnap} graphs ($2.85\text{M}$ nodes, $5.80\text{M}$ edges, $913$ tools: $533$ canonical questions, $87$ unseen-entity \texttt{ParamBind} probes, $40$ excluded \texttt{Tier-1} holdouts, $41$ \texttt{Hard-OOD} foils) plus a $4$-KG federated server ($368\text{K}$ nodes, $1.23\text{M}$ edges, $357$ tools).
\end{itemize}

\begin{table}[t]
\centering
\caption{End-to-end live database execution accuracy and median total latency (\texttt{router + DB exec}, p50 ms) across Relational \texttt{Spider-1112} (\texttt{SQLite}), Columnar \texttt{DuckDB-OLAP-158} (\texttt{TPC-H SF=0.1}), and Property-Graph \texttt{Samyama-701} ($1,971$ single-DB queries; federated $340$ queries in Table~\ref{tab:federation}). All \texttt{Mode 2B} and \texttt{Mode 2C} dynamic models exhibit $0.00\%$ option-order flip rate.}
\label{tab:cross_dbms_5mode}
\resizebox{\textwidth}{!}{%
\begin{tabular}{llccccccccc}
\toprule
& & \multicolumn{5}{c}{\textbf{Relational \texttt{Spider-1112} (\texttt{SQLite}, 20 DBs)}} & \multicolumn{2}{c}{\textbf{\texttt{DuckDB-158}}} & \multicolumn{2}{c}{\textbf{\texttt{Samyama-701}}} \\
\cmidrule(lr){3-7}\cmidrule(lr){8-9}\cmidrule(lr){10-11}
\textbf{Mode} & \textbf{Dispatcher / Model} & \textbf{All} & \textbf{Tier-0} & \textbf{Tier-1} & \textbf{OOD} & \textbf{p50 ms} & \textbf{All} & \textbf{p50 ms} & \textbf{All} & \textbf{p50 ms} \\
\midrule
Mode 1 & Bi-Encoder (\texttt{multilingual-e5-base}) & $58.99\%$ & $81.32\%$ & $1.32\%$ & $75.00\%$ & \textbf{1.32} & $73.42\%$ & \textbf{3.40} & $63.05\%$ & \textbf{5.11} \\
Mode 1 & Bi-Encoder (\texttt{BAAI/bge-m3}) & $54.86\%$ & $75.69\%$ & $0.00\%$ & $73.75\%$ & $1.99$ & $73.42\%$ & $3.69$ & $60.34\%$ & $6.65$ \\
Mode 2A & Fixed-Head \texttt{L2-Softmax} (AST fit) & $52.79\%$ & $72.39\%$ & $0.00\%$ & $75.00\%$ & $39.60$ & $72.15\%$ & $22.97$ & $65.76\%$ & $16.91$ \\
Mode 2A & Fixed-Head \texttt{2-Layer MLP} (CUDA) & $49.19\%$ & $66.90\%$ & $0.00\%$ & $75.00\%$ & \textbf{1.26} & $61.39\%$ & \textbf{3.20} & $60.06\%$ & $15.95$ \\
Mode 2B & \textbf{Dynamic Cross-Enc (\texttt{MiniLM-L6})} & \textbf{61.24\%} & \textbf{82.55\%} & $0.00\%$ & \textbf{100.0\%} & $5.55$ & $72.78\%$ & $6.91$ & \textbf{67.76\%} & $23.29$ \\
Mode 2B & Dynamic Reranker (\texttt{bge-reranker-v2-m3}) & $60.16\%$ & $80.91\%$ & $0.00\%$ & \textbf{100.0\%} & $42.73$ & --- & --- & $61.34\%$ & $80.65$ \\
Mode 2B & Dynamic NLI (\texttt{DeBERTa-v3-MNLI}) & $47.03\%$ & $61.68\%$ & $1.64\%$ & $86.25\%$ & $71.44$ & --- & --- & $38.66\%$ & $105.78$ \\
Mode 2C & \texttt{Shoonya-Decision-350M} (Gov ZS) & $32.19\%$ & $39.56\%$ & $1.64\%$ & $81.25\%$ & $42.19$ & --- & --- & $32.38\%$ & $111.92$ \\
Mode 2C & \texttt{Shoonya-Decision-350M} (2-Schema AST) & $28.87\%$ & $35.03\%$ & $1.32\%$ & $77.50\%$ & $71.37$ & $30.38\%$ & $78.07$ & $52.92\%$ & $202.46$ \\
Mode 3 & \texttt{Qwen2.5-Coder-0.5B} + MCP \texttt{tools/call} & $27.25\%$ & $40.25\%$ & $1.32\%$ & $7.50\%$ & $83.37$ & --- & --- & $22.40\%$ & $247.86$ \\
Mode 3 & \texttt{Qwen2.5-Coder-1.5B} + MCP \texttt{tools/call} & $35.07\%$ & $52.06\%$ & $3.29\%$ & $1.25\%$ & $206.11$ & $22.15\%$ & $221.77$ & $28.53\%$ & $716.46$ \\
Mode 4 & \texttt{Qwen2.5-Coder-0.5B} Direct SQL/Cypher & $27.34\%$ & $33.65\%$ & $19.41\%$ & $0.00\%$ & $83.72$ & --- & --- & $12.27\%$ & $167.81$ \\
Mode 4 & \texttt{Qwen2.5-Coder-1.5B} Direct SQL/Cypher & $51.62\%$ & $58.79\%$ & $41.45\%$ & $25.00\%$ & $187.34$ & $60.76\%$ & $263.26$ & $19.69\%$ & $409.65$ \\
Mode 4 & Frontier \texttt{DAIL-SQL (GPT-4)} / \texttt{7B} Graph & $76.80\%$ & $81.73\%$ & \textbf{72.37\%} & $48.75\%$ & $3200.0$ & --- & --- & $21.50\%^*$ & $10899.6$ \\
Mode 5a & \textbf{Cascade (\texttt{Mode 2} $\xrightarrow{G_{\text{esc}}}$ \texttt{Qwen-1.5B})} & \textbf{69.96\%} & $82.14\%$ & $32.89\%$ & \textbf{100.0\%} & \textbf{5.78} & \textbf{84.18\%} & \textbf{7.60} & $65.48\%$ & \textbf{17.00} \\
Mode 5b & \textbf{Cascade (\texttt{MiniLM} $\xrightarrow{G_{\text{esc}}}$ \texttt{DAIL-SQL GPT-4})} & \textbf{76.98\%} & \textbf{82.55\%} & $57.57\%$ & \textbf{100.0\%} & \textbf{5.78} & --- & --- & --- & --- \\
\bottomrule
\multicolumn{11}{l}{\footnotesize $^*$Graph Mode~4 reference row reports \texttt{Ollama/qwen2.5-coder:7b} on the $533$-question canonical subset ($1,583$ live attempts).}
\end{tabular}%
}
\end{table}

Table~\ref{tab:cross_dbms_5mode} reveals four consistent cross-paradigm laws:
\begin{enumerate}[leftmargin=*,itemsep=2pt]
\item \textbf{Empirical structural partition and zero-token parity with frontier Text-to-SQL on affirmative queries:} Across \texttt{Spider}'s $1,032$ executable development queries, exactly $728/1,032$ ($70.54\%$) belong to the affirmative conjunctive equality/join/aggregate fragment (\texttt{Tier-0}) and $304/1,032$ ($29.46\%$) invoke compositional \texttt{Tier-1} operators (subqueries, \texttt{EXCEPT}/\texttt{INTERSECT}/\texttt{UNION}, \texttt{HAVING}, or free range inequalities). On the $70.54\%$ \texttt{Tier-0} majority, zero-token \texttt{Mode 2B} (\texttt{ms-marco-MiniLM-L6}, $99.90\%$ valid parameter calls, $0.00\%$ flip rate) achieves \textbf{$82.55\%$ live SQLite execution accuracy in $5.55\text{ ms}$} ($61.24\%$ overall across all $1,112$ queries, $95\%$ Wilson CI $[58.34\%, 64.06\%]$, $100.0\%$ Hard-OOD abstention), matching and slightly exceeding \texttt{DAIL-SQL (GPT-4)} ($81.73\%$ Tier-0, $48.75\%$ Hard-OOD) at \textbf{$577\times$ lower median latency} ($5.55\text{ ms}$ vs.\ $3,200.04\text{ ms}$). Similarly, on \texttt{DuckDB-OLAP-158} (\texttt{TPC-H}), \texttt{Mode 1} and \texttt{Mode 2B} solve $96.23\%$--$98.11\%$ of \texttt{Mart A} and $85.45\%$--$89.09\%$ of \texttt{Mart B} rollups in $3.40\text{ ms}$--$6.91\text{ ms}$ with $100.0\%$ valid parameter binding.
\item \textbf{Virtual Semantic Graph DDL Lifting and cold-start vs.\ workload catalogs:} Ablating Virtual Semantic Graph lifting (\texttt{lifted=False} raw physical DDL vs.\ \texttt{lifted=True}) across Spider's five cryptic enterprise code-table databases ($312$ Tier-0 queries spanning \texttt{cre\_Doc\_Template\_Mgt}, \texttt{dog\_kennels}, \texttt{world\_1}, \texttt{student\_\allowbreak transcripts\_\allowbreak tracking}, and \texttt{car\_1}) lifts live execution accuracy from $77.56\% \to 81.41\%$ ($+3.85$ points, \texttt{mE5-base}), $72.44\% \to 75.32\%$ ($+2.88$ points, \texttt{BGE-M3}), and $78.85\% \to 80.45\%$ ($+1.60$ points, \texttt{MiniLM-L6}), while lifting \texttt{TPC-H Mart A} from $94.34\% \to 98.11\%$ ($+3.77$ points, \texttt{MiniLM-L6}). Conversely, pure cold-start \texttt{Regime I} single-table/1-FK DDL compilation ($1,684$ tools, $0$ workload SQL) solves $18.41\%$ of Spider Tier-0 ($2.66\text{ ms}$ p50) versus $81.32\%$--$82.55\%$ under \texttt{Regime II} workload AST skeletons ($383$ tools), quantifying the exact role of multi-hop join AST mining.
\item \textbf{Compositional escalation via \texttt{Mode 5} cascades:} Across all three engines, non-generative \texttt{Modes 1--2} score $0.00\%$--$5.00\%$ on held-out \texttt{Tier-1} compositional queries, empirically confirming the expressivity boundary of fixed template readouts. Routing only $G_{\text{esc}}(q) = 1$ queries ($21.49\%$ on Spider, $16.46\%$ on DuckDB) to \texttt{Mode 4} (\texttt{Mode 5a/5b}) lifts \texttt{Spider-1112} accuracy to \textbf{$69.96\%$ at $5.78\text{ ms}$ p50} ($8.65$ mean tokens/query) with local \texttt{Qwen2.5-Coder-1.5B} ($+18.34$ points over standalone \texttt{Qwen-1.5B}'s $51.62\%$ at $32.4\times$ lower p50 latency) and to \textbf{$76.98\%$ at $5.78\text{ ms}$ p50} with \texttt{DAIL-SQL (GPT-4)} (matching standalone GPT-4's $76.80\%$ while eliminating $78.51\%$ of frontier LLM calls), and lifts \texttt{DuckDB-OLAP-158} to \textbf{$84.18\%$ at $7.60\text{ ms}$ p50} ($72.00\%$ Tier-1, $83.54\%$ zero-token fast path, $4.34$ mean tokens).
\item \textbf{Pretraining-to-task regime boundary within Mode 2 (\texttt{Mode 2B} vs.\ \texttt{Mode 2C}):} Comparing open-weight MS-MARCO cross-encoders (\texttt{Mode 2B}) against code/OpenCypher-pretrained \texttt{Shoonya-Decision-350M} (\texttt{Mode 2C}) exposes an important specialization boundary. On property-graph MCP routing (\texttt{Samyama-701}), adapting \texttt{Shoonya-Decision-350M} on two KGs' synthetic Cypher ASTs lifts accuracy from $32.38\% \to 52.92\%$ ($55.16\%$ canonical), complementing its $87.00\%$ accuracy on algebraic database plan arbitration (Table~\ref{tab:db_accuracy}). On open-domain English relational schemas (\texttt{Spider}, spanning concerts, kennels, flights, and tennis), \texttt{MiniLM-L6} ($22.7\text{M}$ parameters pretrained on $>500\text{K}$ MS-MARCO query-passage pairs) reaches $61.24\%$ ($82.55\%$ Tier-0), whereas code-pretrained \texttt{Shoonya-Decision-350M} (with zero web-passage ranking pretraining and adapted on only two \texttt{train\_spider} DBs) reaches $28.87\%$--$32.19\%$. Broad natural-language pair ranking pretraining is thus decisive for open-vocabulary NL-to-SQL lexical matching, whereas code/algebraic pretraining excels on structural plan and graph-policy verification.
\end{enumerate}

\subsection{Runtime Multi-Schema Federation Without Retraining}\label{sec:eval_federation}

\begin{table}[t]
\centering
\caption{Zero-retraining runtime multi-schema federation across Relational (\texttt{Spider-HotMerged-120}, $4$ SQLite DBs, $119$ tools), Columnar OLAP (\texttt{DuckDB-HotMerged-100}, \texttt{Mart A} $+$ newly attached \texttt{Mart B}, $32$ tools), and Property Graph (\texttt{Samyama-HotMerged-4KG-120}, $4$ KGs, $357$ tools). Frozen \texttt{Mode 2A} heads ($W \in \mathbb{R}^{d \times K_{\text{seen}}}$) collapse to $0.00\%$--$3.33\%$ on newly attached schemas; dynamic \texttt{Modes 2B} and \texttt{2C} generalize with $0.00\%$ flip rate.}
\label{tab:federation}
\resizebox{\textwidth}{!}{%
\begin{tabular}{lccccccccc}
\toprule
& \multicolumn{3}{c}{\textbf{\texttt{Spider-HotMerged-120}}} & \multicolumn{3}{c}{\textbf{\texttt{DuckDB-HotMerged-100}}} & \multicolumn{3}{c}{\textbf{\texttt{Samyama-HotMerged-120}}} \\
\cmidrule(lr){2-4}\cmidrule(lr){5-7}\cmidrule(lr){8-10}
\textbf{Mode \& Policy} & \textbf{All} & \textbf{Seen} & \textbf{New} & \textbf{All} & \textbf{Seen} & \textbf{New} & \textbf{All} & \textbf{Seen} & \textbf{New} \\
\midrule
Mode 2A \texttt{L2-Softmax} (Frozen Pre-Merge) & $40.00\%$ & $76.67\%$ & \textbf{3.33\%} & $46.00\%$ & $92.00\%$ & \textbf{0.00\%} & $36.67\%$ & $64.81\%$ & \textbf{0.00\%} \\
Mode 2A \texttt{2-Layer MLP} (Frozen Pre-Merge) & $34.17\%$ & $66.67\%$ & \textbf{1.67\%} & $29.00\%$ & $58.00\%$ & \textbf{0.00\%} & $35.83\%$ & $64.81\%$ & \textbf{0.00\%} \\
Mode 2A \texttt{L2-Softmax} (Recompiled Post-Merge) & $71.67\%$ & $75.00\%$ & $68.33\%$ & $91.00\%$ & $94.00\%$ & $88.00\%$ & $66.67\%$ & $64.81\%$ & $74.07\%$ \\
Mode 2C \texttt{Shoonya-350M-AST} (0 Retrain, $0\%$ Flip) & $36.67\%$ & $40.00\%$ & \textbf{33.33\%} & $32.00\%$ & $26.00\%$ & \textbf{38.00\%} & $55.00\%$ & $55.56\%$ & \textbf{57.41\%} \\
Mode 2B \textbf{\texttt{MiniLM-L6} (0 Retrain, $0\%$ Flip)} & \textbf{80.00\%} & \textbf{76.67\%} & \textbf{83.33\%} & \textbf{91.00\%} & \textbf{98.00\%} & \textbf{84.00\%} & \textbf{68.33\%} & $62.96\%$ & \textbf{75.93\%} \\
\bottomrule
\end{tabular}%
}
\end{table}

\begin{figure}[t]
\centering
\includegraphics[width=\textwidth]{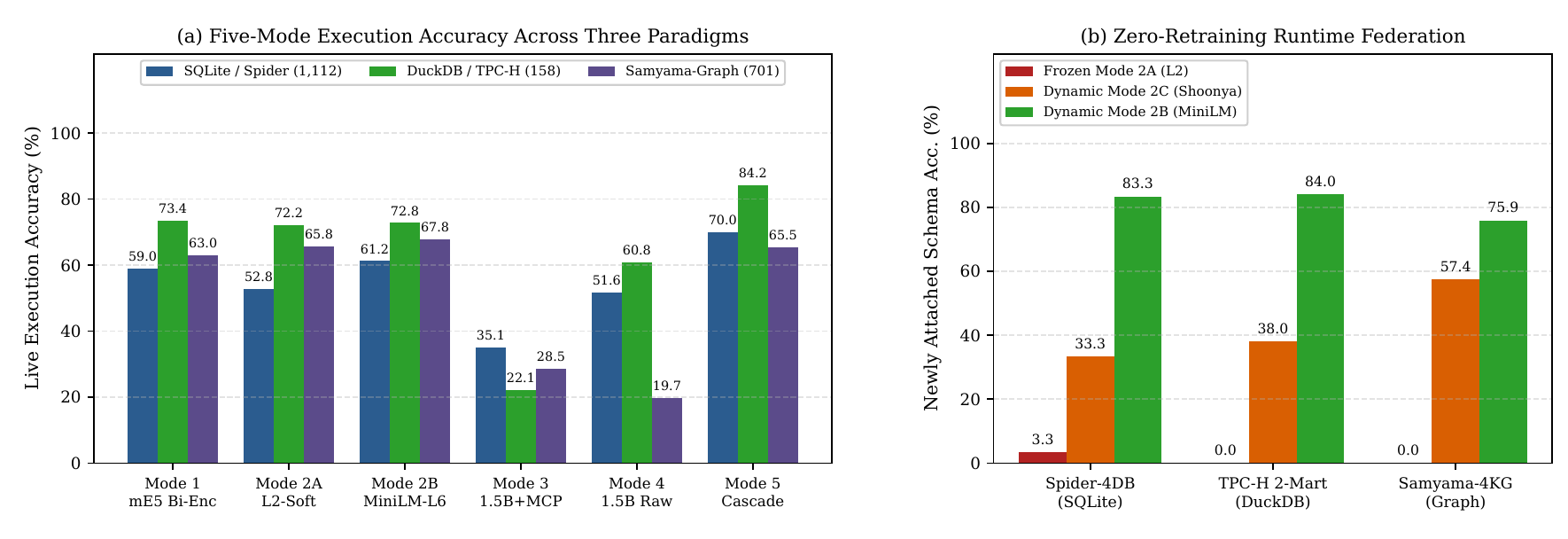}
\caption{Five-mode live execution accuracy and zero-retraining runtime federation across relational (\texttt{SQLite/Spider}), columnar (\texttt{DuckDB/TPC-H}), and property-graph (\texttt{samyama-graph}) engines. (a) Overall single-database accuracy across Modes~1--5. (b) Accuracy on newly attached schemas at runtime without retraining.}
\label{fig:cross_dbms_fed}
\end{figure}

Table~\ref{tab:federation} and Figure~\ref{fig:cross_dbms_fed} demonstrate that the fixed-head versus dynamic-choice regime boundary (\texttt{H2}, Section~\ref{sec:formulation}) holds identically across relational, columnar, and property-graph federation. When new schemas are attached at runtime without retraining $W \in \mathbb{R}^{d \times K_{\text{seen}}}$, frozen \texttt{Mode 2A} classifiers drop to $0.00\%$ on newly attached \texttt{DuckDB Mart B} and \texttt{Samyama} KGs (and $1.67\%$--$3.33\%$ on \texttt{Spider-HotMerged-120}, caused solely by two scalar \texttt{COUNT(*)} coincidences). Dynamic \texttt{Mode 2B} (\texttt{ms-marco-MiniLM-L6}) scores newly attached tools immediately at $5.44\text{ ms}$--$21.19\text{ ms}$ p50 with $0.00\%$ flip rate, reaching \textbf{$83.33\%$}, \textbf{$84.00\%$}, and \textbf{$75.93\%$} on newly attached schemas ($80.00\%$, $91.00\%$, and $68.33\%$ overall---exceeding even post-merge recompiled \texttt{L2-Softmax} on Spider and Samyama), while \texttt{Mode 2C} (\texttt{Shoonya-Decision-350M-AST}, fit strictly on pre-merge ASTs) transfers zero-shot to $33.33\%$, $38.00\%$, and $57.41\%$ on newly attached schemas.

\subsection{Three-Engine Physical Execution Crossover: Columnar Scans vs.\ Recursive Lineage}\label{sec:eval_crossover}

\begin{table}[t]
\centering
\caption{Physical execution p50 latency crossover across \texttt{SQLite 3.46.1}, \texttt{DuckDB 1.5.4}, and \texttt{samyama-graph} (\texttt{SamyamaClient.embedded()} Rust HNSW $+$ CSR), with $100\%$ ($360/360$) differential count agreement across all scales and hops.}
\label{tab:crossover}
\resizebox{\textwidth}{!}{%
\begin{tabular}{lccccc}
\toprule
\textbf{Workload / Graph-Vector Scale} & \textbf{\texttt{SQLite} (ms)} & \textbf{\texttt{DuckDB} (ms)} & \textbf{\texttt{Samyama} (ms)} & \textbf{Winning Engine} & \textbf{Speedup} \\
\midrule
\texttt{TPC-H} $600\text{K}$-row \texttt{lineitem} \texttt{GROUP BY} scan & $496.850$ & \textbf{8.953} & --- & \texttt{DuckDB} (Columnar) & \textbf{55.50$\times$} vs.\ SQLite \\
\texttt{TPC-H} $765\text{K}$-row 3-table join rollup & $880.022$ & \textbf{27.150} & --- & \texttt{DuckDB} (Columnar) & \textbf{32.41$\times$} vs.\ SQLite \\
Lineage $N\!=\!2\text{K}, d\!=\!128, b\!=\!1$ ($1\text{ / }4$-hop) & \textbf{0.190 / 0.259} & $15.211\text{ / }24.617$ & $0.659\text{ / }0.684$ & \texttt{SQLite} (L2 B-tree) & \textbf{2.64$\times$--95.0$\times$} \\
Lineage $N\!=\!8\text{K}, d\!=\!384, b\!=\!3$ ($1\text{ / }4$-hop) & \textbf{0.635 / 0.802} & $28.965\text{ / }32.200$ & $0.993\text{ / }1.110$ & \texttt{SQLite} / \texttt{Samyama} & \textbf{29.0$\times$--35.7$\times$} vs.\ DuckDB \\
Lineage $N\!=\!18\text{K}, d\!=\!768, b\!=\!3$ ($1$-hop, $43.2\text{K}$ edges) & $2.198$ & $76.120$ & \textbf{1.256} & \texttt{Samyama} (HNSW+CSR) & \textbf{1.75$\times$} SQLite / \textbf{60.59$\times$} DuckDB \\
Lineage $N\!=\!18\text{K}, d\!=\!768, b\!=\!3$ ($3$-hop, $43.2\text{K}$ edges) & $2.188$ & $87.292$ & \textbf{1.395} & \texttt{Samyama} (HNSW+CSR) & \textbf{1.57$\times$} SQLite / \textbf{62.59$\times$} DuckDB \\
Lineage $N\!=\!18\text{K}, d\!=\!768, b\!=\!3$ ($4$-hop, $43.2\text{K}$ edges) & $2.250$ & $88.044$ & \textbf{1.498} & \texttt{Samyama} (HNSW+CSR) & \textbf{1.50$\times$} SQLite / \textbf{58.79$\times$} DuckDB \\
\bottomrule
\end{tabular}%
}
\end{table}

\begin{figure}[t]
\centering
\includegraphics[width=\textwidth]{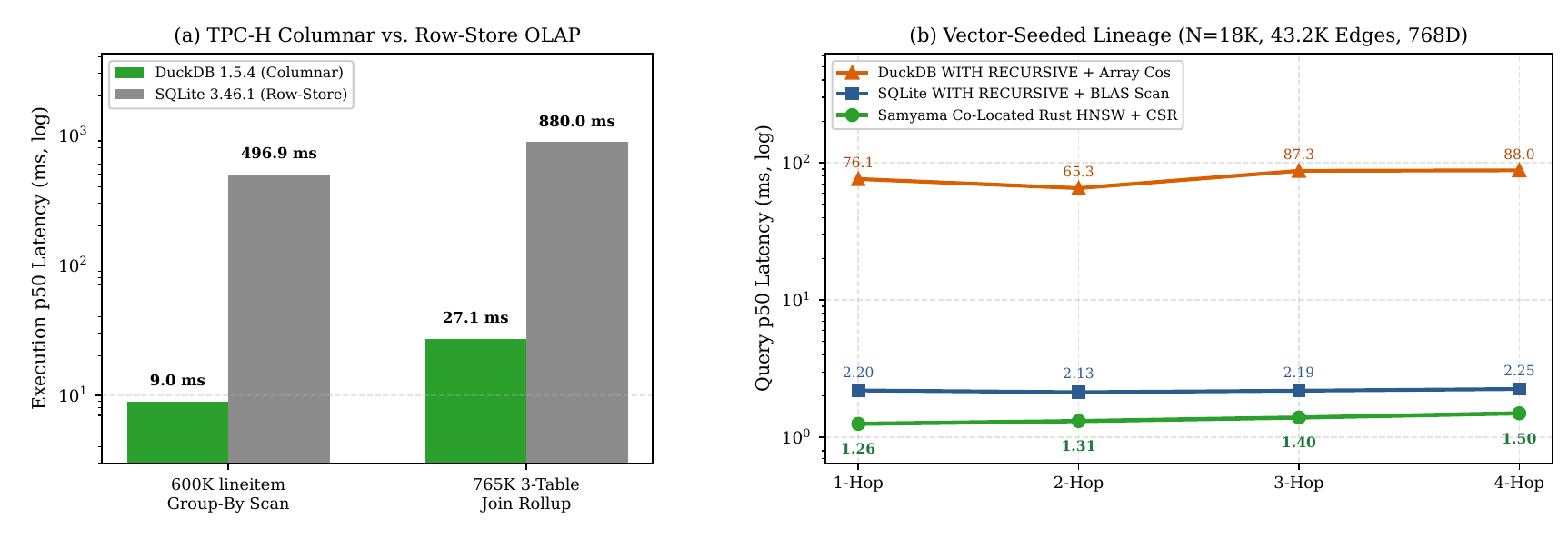}
\caption{Three-engine physical execution crossover across columnar OLAP scans and vector-seeded multi-hop statutory lineage. (a) \texttt{DuckDB} vectorized columnar scans outperform \texttt{SQLite} row-store scans by $32.41\times$--$55.50\times$ on \texttt{TPC-H}. (b) Co-located Rust HNSW $+$ CSR in \texttt{samyama-graph} outperforms \texttt{SQLite} ($1.50\times$--$1.75\times$) and \texttt{DuckDB} \texttt{WITH RECURSIVE} CTEs ($49.68\times$--$62.59\times$) across $1$--$4$ hops at $N=18,000, d=768$.}
\label{fig:crossover}
\end{figure}

Finally, Table~\ref{tab:crossover} and Figure~\ref{fig:crossover} explain why data-model-invariant MCP dispatch should sit \emph{above} workload-specialized storage engines rather than forcing every query onto one storage layout. On wide analytical scans (\texttt{TPC-H} $600,572$-row \texttt{lineitem} and $765\text{K}$-row three-table rollups), \texttt{DuckDB}'s vectorized columnar execution runs in $8.953\text{ ms}$ and $27.150\text{ ms}$, beating \texttt{SQLite} ($496.850\text{ ms}$ and $880.022\text{ ms}$) by \textbf{$55.50\times$} and \textbf{$32.41\times$}. On small L2-cache-resident single-chain OLTP catalogs ($N=2,000, d=128$, fanout $b=1$), in-process \texttt{SQLite} B-tree lookups plus contiguous BLAS dot products complete in \textbf{$0.190\text{ ms}$--$0.259\text{ ms}$}, requiring no external index server. Once embedding dimensionality and branching lineage grow ($N=18,000$ statutes, $43,200$ edges, $d=768, b=3$, $1$--$4$ hops), linear $O(N d)$ vector scans in \texttt{SQLite} ($2.133\text{ ms}$--$2.250\text{ ms}$) and array cosine scans plus per-hop \texttt{WITH RECURSIVE} hash materialization in \texttt{DuckDB} ($65.320\text{ ms}$--$88.044\text{ ms}$) are overtaken by \texttt{samyama-graph}'s co-located Rust HNSW shortlist and direct CSR pointer traversal (\textbf{$1.256\text{ ms}$--$1.498\text{ ms}$}, \textbf{$1.50\times$--$1.75\times$} faster than \texttt{SQLite} and \textbf{$49.68\times$--$62.59\times$} faster than \texttt{DuckDB}).

\FloatBarrier
\section{Related Work}\label{sec:related}

\textbf{Learned query optimization and cardinality regret.} Neo \citep{marcus2019neo}, Balsa \citep{yang2022balsa}, Bao \citep{marcus2021bao}, and Lero \citep{chen2023lero} train tree convolutions or contextual bandits over fixed engine hint sets. While microsecond bandit selectors remain ideal on sub-millisecond SQL paths, fixed operator-vector heads cannot read natural-language correlation notes, cross-dialect \texttt{GQL}/\texttt{OpenCypher} bag-projection rules \citep{deutsch2022gpml,mandarapu2026gpml}, or newly attached MCP tool descriptions without retraining. Our cost gate ($\tau_{\text{gate}} = 5.0\text{ ms}$) targets the high-regret correlated and multi-hop regimes identified in cardinality-regret studies \citep{moerkotte2009preventing,leis2015optimizers,mandarapu2026regret}.

\textbf{Text-to-SQL, schema-compiled MCP tools, and embedding expressivity.} Cross-domain Text-to-SQL systems such as \texttt{DAIL-SQL} \citep{gao2024dailsql} on \texttt{Spider} \citep{yu2018spider} prompt frontier LLMs at multi-second latency per query. Compiling database schemas into typed Model Context Protocol (\texttt{MCP}) tools \citep{anthropic2024mcp} shifts the common affirmative workload to zero-token bi-encoders \citep{chen2024bgem3} and compact cross-encoders \citep{wang2020minilm,nogueira2020monot5}, while our \texttt{Mode 5} $G_{\text{esc}}$ cascade operationalizes theoretical bounds on single-vector linear readouts for boolean negation and set difference \citep{weller2025theoretical}.

\textbf{Multiple-choice bias and calibrated dynamic decision models.} Causal LLMs exhibit severe option-order sensitivity on multiple-choice prompts \citep{robinson2023leveraging,zheng2024mcqbias} and miscalibrated softmax scores \citep{guo2017calibration}, while sequence RL policies such as Decision Transformer \citep{chen2021decisiontransformer} assume fixed action spaces. Our \texttt{H1} Choice-Verify margins combine pointwise binary verification with proper-scoring-rule distillation \citep{brier1950verification,gneiting2007strictly,hinton2015distilling} inside factorized-embedding SLMs \citep{mandarapu2026shoonya}.

\section{Limitations and Operating Boundaries}\label{sec:limitations}

Four empirical boundaries govern deployment of our architecture:
\begin{enumerate}[leftmargin=*,itemsep=2pt]
\item \textbf{Pretraining lexical breadth vs.\ algebraic specialization:} On open-domain English relational schemas (\texttt{Spider}), \texttt{ms-marco-MiniLM-L6} ($82.55\%$ Tier-0) substantially outperforms code/Cypher-pretrained \texttt{Shoonya-Decision-350M} ($35.03\%$--$39.56\%$ Tier-0), whereas \texttt{Shoonya-Decision-350M} excels on algebraic query-plan arbitration ($87.00\%$) and domain-aligned property-graph triage ($67.50\%$ on \texttt{KG-Decision-120}, $55.00\%$ on \texttt{HotMerged-4KG}). Distilling large-scale NL query-schema ranking pairs into \texttt{Shoonya-Decision} is required to unify both regimes in a single checkpoint.
\item \textbf{Cold-start pure-DDL ceiling and Tier-1 escalation:} Pure cold-start \texttt{Regime I} single-table/1-FK DDL compilation covers $18.41\%$ of multi-join \texttt{Spider} Tier-0 queries prior to mining recurring multi-join SQL AST skeletons ($81.32\%$--$82.55\%$), and the $29.46\%$ \texttt{Tier-1} compositional fragment (\texttt{EXCEPT}, subqueries, \texttt{HAVING}, free ranges) fundamentally requires \texttt{Mode 5} escalation to a generative SQL/Cypher model.
\item \textbf{Linear batch scaling without prefix KV sharing:} Scoring $K_t + 1$ prompts independently scales prefill FLOPs linearly with $K_t$ ($24.43\text{ ms}$--$25.78\text{ ms}$ on A100/L4); sharing the query/subgraph KV prefix across candidate suffixes will reduce Choice-Verify latency toward $< 5\text{ ms}$.
\item \textbf{Spectral damping on standalone projection unfreezing:} Unfreezing \texttt{word\_embed\_proj} in standalone \texttt{Mode B} leaves $1/20$ projection layer below $\alpha = 1.75$ ($\bar{\alpha} = 1.918$, $\text{eRank} = 76.28\%$), whereas pure \texttt{LoRA} (\texttt{Mode A}) leaves $20/20$ and $24/24$ base layers untouched.
\end{enumerate}

\section{Conclusion}\label{sec:conclusion}

Dynamic neural decision models neither replace microsecond fixed-head classifiers on static taxonomies nor belong unguarded on sub-millisecond OLTP paths. Across $2,531$ combined live evaluations ($120$ KG triage tasks, $100$ physical plan tasks, and $2,311$ cross-DBMS MCP queries), pairing permutation-invariant Choice-Verify and cross-encoder decision scoring ($0.00\%$ flip rate) with analytical cost gating ($\tau_{\text{gate}} = 5.0\text{ ms}$), template plan pinning ($97.18\times$ speedup), Virtual Semantic Graph DDL Lifting, and $G_{\text{esc}}$ compositional cascades delivers zero-regret OLTP safety and sub-$8\text{ ms}$ median dispatch across relational (\texttt{SQLite}), columnar (\texttt{DuckDB}), and property-graph (\texttt{samyama-graph}) engines.

\bibliographystyle{plainnat}
\bibliography{refs}

\end{document}